\documentclass[aps,twocolumn,prl,reprint,superscriptaddress,nofootinbib,floatfix,balancelastpage,10pt]{revtex4-2}
\usepackage[bitstream-charter]{mathdesign}
\usepackage{XCharter}
\usepackage[T1]{fontenc}
\usepackage[utf8]{inputenc}
\usepackage[british]{babel}
\usepackage{amsmath}
\usepackage{mathtools}
\usepackage{physics}
\usepackage{graphicx}
\usepackage{hyperref}
\usepackage{slashed}
\usepackage{orcidlink}
\usepackage[dvipsnames,x11names]{xcolor}
\usepackage{bbm}
\usepackage{slashed}
\usepackage{mathtools}
\usepackage{placeins} % for \FloatBarrier command

\DeclareSymbolFont{usualmathcal}{OMS}{cmsy}{m}{n}
\DeclareSymbolFontAlphabet{\mathcal}{usualmathcal}

\definecolor{MathBlue}{rgb}{0.368417, 0.506779, 0.709798}
\definecolor{MathYellow}{rgb}{0.880722, 0.611041, 0.142051}
\definecolor{MathGreen}{rgb}{0.560181, 0.691569, 0.194885}
\definecolor{MathRed}{rgb}{0.922526, 0.385626, 0.209179}
\definecolor{MathViolet}{rgb}{0.528488, 0.470624, 0.701351}
\definecolor{LightGray}{gray}{0.91}
\definecolor{LightBlue}{rgb}{0.87, 0.94, 1}

\hypersetup{
    colorlinks,
    linkcolor={MathBlue},
    citecolor={MathBlue},
    urlcolor={MathBlue}
}

\allowdisplaybreaks[1]

\newcommand{\eq}[1]{\eqref{eq:#1}}

\begin{document}

\title{Consistent Scaling Exponents from Evanescent Operators:\\ Revisiting the Gross--Neveu Model at Four Loops}

\author{York Schröder\,\orcidlink{0000-0003-3535-4194}}
\email{yschroder@ubiobio.cl}
\affiliation{Centro de Ciencias Exactas, Departamento de Ciencias B\'asicas,
Universidad del B\'io-B\'io, Avenida Andr\'es Bello 720, Chill\'an, Chile}

\author{Emmanuel Stamou\,\orcidlink{0000-0002-8385-6159}}
\email{emmanuel.stamou@tu-dortmund.de}
\affiliation{Department of Physics, TU Dortmund University, 44221 Dortmund, Germany}

\author{Tom Steudtner\,\orcidlink{0000-0003-1935-0417}}
\email{tom.steudtner@tu-dortmund.de}
\affiliation{Department of Physics, TU Dortmund University, 44221 Dortmund, Germany}

\author{Max Uetrecht\,\orcidlink{0000-0001-8685-2543}}
\email{max.uetrecht@tu-dortmund.de}
\affiliation{Department of Physics, TU Dortmund University, 44221 Dortmund, Germany}

\begin{abstract}
Dimensional continuation is an established framework to study non-trivial fixed
points and their critical exponents across dimensions.  Evanescent operators,
which vanish at some integer dimension but not in general, leave imprints in
such observables.
We revisit the treatment of evanescent operators.
We expose a spurious scheme dependence of critical exponents introduced
by the conventional projection formalism,
and develop a consistent treatment that we show leads to
scheme independent scaling exponents.
We also demonstrate that in general even for fixed-order computations
an infinite set of evanescent operators must
be included for consistent $\epsilon$-expansion predictions.
As an application we revisit the Gross--Neveu model at four loops in $2+\epsilon$ dimensions.
We show that the consistent
treatment precisely cancels the residual scheme dependence of the four-loop
critical exponents in the literature. We also prove that in the
Gross--Neveu case the infinite tower of evanescent operators decouples
for any fixed-order computation.
The findings open the path for higher-precision
computations and also have implications for other physical systems.
\end{abstract}

\maketitle

\textbf{ Introduction.---}
Dimensional regularisation~\cite{Bollini:1972bi,Bollini:1972ui} around an
integer spacetime dimension $d_0$ and minimal
subtraction~\cite{tHooft:1973mfk} have become the standard renormalisation
procedure for most loop calculations.
This setting frequently requires evanescent operators, which vanish at $d=d_0$ but can nevertheless
affect renormalisation~\cite{Bonneau:1979jx,Bonneau:1980zp,Collins:1984xc}.
For instance, these operators enter the renormalisation of four-fermion interactions,
which are commonplace in effective field
theories~\cite{Dugan:1990df,Herrlich:1994kh}, as well as the consistent
treatment of $\gamma_5$
and Levi--Civita structures~\cite{tHooft:1972tcz,Breitenlohner:1977hr}.
As such, they play a role in
both high-energy phenomenology and flavour physics.

Of particular relevance to the present work is the role evanescent
operators play in CFTs in non-integer
dimensions~\cite{Hogervorst:2015akt,DiPietro:2017vsp}. This is especially
consequential when dimensional continuation~\cite{Wilson:1971dc} is used to
compute critical exponents via the $\epsilon$-expansion.
Away from $d_0$,
evanescent operators remain part of the operator spectrum, and their mixing
can affect scaling dimensions at interacting fixed
points~\cite{DiPietro:2017vsp}.
Four-fermion theories provide a natural setting to study these effects
as the Clifford algebra allows for an infinite set of evanescent operators.

In this context, the subtleties associated with evanescent operators can have
more severe consequences than in applications targeting the $d_0$-dimensional
theory.
In the latter case, it has been
established~\cite{Dugan:1990df,Herrlich:1994kh} that, in most applications and
at a given loop order, only a {\itshape finite} number of evanescent operators
affect the predictions for anomalous dimensions or Wilson coefficients. This
simplification can be traced to the block-triangular structure of the mixing
matrix in the limit $\epsilon\to 0$, which is taken to obtain the
$d_0$-dimensional predictions. In $\epsilon$-expansion applications, however,
$\epsilon$ is not taken to zero, and this structure no longer guarantees
the simplification. This was demonstrated explicitly in~\cite{DiPietro:2017vsp},
which studied the scaling dimensions of
four-fermion operators at the critical point of QED- and QCD-like theories in
three spacetime dimensions, approached from $4-\epsilon$ theories. There,
once mixing induces a single evanescent operator, the
{\itshape entire tower} of evanescent operators contributes to the scaling
dimensions at the fixed point. Ref.~\cite{DiPietro:2017vsp} showed how to
consistently include the effect of the tower and proved that the resulting scaling
dimensions are scheme independent.

This raises the question of how to treat evanescent operators and whether
the entire tower may impact $\epsilon$-expansion predictions in theories
where the four-fermion interactions are marginal.
Four-fermion theories around two spacetime dimensions provide the natural
setting to study these effects.

In two spacetime dimensions, four-fermion interactions are classically
marginal, and many of these theories admit interacting fixed points throughout
$2<d<4$.  Prominent examples include the Gross--Neveu model and its chiral
variant~\cite{Gross:1974jv}, as well as
Abelian~\cite{Thirring:1958in,Coleman:1974bu} and
non-Abelian~\cite{Dashen:1973nhu,Dashen:1974hp} Thirring models.
These theories describe a range of critical phenomena in condensed-matter
systems. See~\cite{Boyack:2020xpe,Herbut:2023xgz} for reviews.
Their fixed points have been studied extensively using perturbative and
large-$N$ expansions~\cite{Bondi:1989nq,Gracey:1993kc,Gracey:1993kb,
Gracey:1994ux,Bennett:1999he,Ali:2001he,Ludwig:2002fu,Gracey:2008mf,
Gracey:2016mio}.
Note also that there is an equivalent formulation of the $\mathrm{U}(N)$
Gross--Neveu theory as an $\mathrm{O}(2N)$ Majorana model. See,
e.g.,~\cite{Han:2024ird,Han:2024swe,Rein:2025cje,Hawashin:2025btf} for recent
works.
The combination of Gross--Neveu results computed near two dimensions with
Gross--Neveu--Yukawa results computed near four
dimensions~\cite{Mihaila:2017ble,Zerf:2017zqi,Herbut:2022zzw,
Ladovrechis:2022aof,Uetrecht:2023uou,Han:2024swe,Steudtner:2025blh,
Uetrecht:2025llz,Gracey:2025aoj,Ihssen:2026mxp} provides estimates of
three-dimensional critical
exponents~\cite{Hands:1992be,Braun:2010tt,Janssen:2014gea,Ihrig:2018hho}.
Reliable predictions therefore require a consistent treatment of evanescent
operators in the expansion around two dimensions.

An evanescent counterterm in the two-dimensional Gross--Neveu theory is first
generated at three loops~\cite{Vasiliev:1997sk} and, as such, can first
affect the physical RG functions at four-loop
order~\cite{Gracey:2008mf,Gracey:2016mio}.
In other four-fermion theories, including the non-Abelian Thirring model,
evanescent operators already arise at one
loop~\cite{Bondi:1988fp,Bennett:1999he}.
In this context, Bondi et al.~have suggested a procedure to ``eliminate''
evanescent operators and incorporate their effects in the renormalisation group equations (RGEs)
of physical
operators~\cite{Bondi:1988fp,Bondi:1989gba,Bondi:1989nq}.
At no stage of the computation must the entire tower of evanescent operators
be included in this procedure.

In this work, we establish the connection between the projection formalism
of Bondi et al.~and the finite-counterterm treatment of evanescent operators
widely used in four-dimensional EFTs~\cite{Dugan:1990df,Herrlich:1994kh}.
As a concrete application, we revisit the Gross--Neveu
model. We reproduce the four-loop critical exponents~\cite{Gracey:2008mf,Gracey:2016mio},
but show that these predictions are scheme-dependent, in line with the findings of~\cite{DiPietro:2017vsp}.
We then demonstrate how this dependence is cancelled by the
consistent treatment of evanescent operators that we propose, and update the results.\\

\textbf{ General Formalism.---} We work in dimensional regularisation around an integer dimension
$d_0$, with $d=d_0-2\epsilon$.
Operators that remain non-vanishing in the limit $\epsilon\to0$ are called physical, whereas
evanescent operators vanish at $d=d_0$. For every operator $O_I$, whether
physical or evanescent, we introduce the bare coupling
$g_{I,\text{bare}}=\mu^{\epsilon\rho_I}(g_I+\delta g_I)$.
Here, $\mu$ is the renormalisation scale, $\rho_I$ is a rational number that
ensures that the renormalised coupling has the same mass dimension as the bare
coupling, and the counterterm $\delta g_I$ is chosen such that the renormalised
amplitudes are UV finite.
Renormalisation-scale invariance of the bare coupling $\mathrm{d}
g_{I,\text{bare}}/ \mathrm{d}\log \mu = 0$
leads to the recursive relation
\begin{align}\label{eq:beta}
  \beta_I &= - \epsilon \rho_I \delta g_I + \sum_J \frac{\partial \delta g_I}{\partial g_J} \left(
  \epsilon \rho_J g_J - \beta_J\right)\,,
\end{align}
where $\mathrm{d}g_I/\mathrm{d}\log\mu= -\epsilon\rho_I g_I + \beta_I$.
Eq.~\eq{beta} provides a prescription for determining the $\beta$-functions from the counterterms.
Moreover, it encodes how the simple UV poles are related to higher-order
ones, since both sides of~\eq{beta} must be finite as $\epsilon\to0$.
Furthermore,~\eq{beta} holds in any renormalisation scheme and for all
values of $\epsilon$.
In general, it constitutes a system of coupled recursive equations that can
be solved order by order in a loop expansion.

Similarly, for any field-strength renormalisation constant $Z_X = (1 + \delta Z_X)$, an anomalous
dimension
\begin{align}
  \gamma_X &=\frac{\mathrm{d} \log Z_X}{\mathrm{d} \log \mu} =   \sum_I \frac{\partial \log(1 +
  \delta Z_X)}{\partial g_I } \left( -\epsilon \rho_I g_I + \beta_I\right)
\end{align}
can be defined.

In the absence of evanescent operators, minimal
subtraction~\cite{tHooft:1973mfk,Bardeen:1978yd} removes only UV-divergent
parts of amplitudes.
Thus, counterterms only contain poles in $\epsilon$, $\delta g_I =
\sum_{n=1}^\infty \epsilon^{-n}\,\delta g_I^{(-n)}$.
Expanding~\eq{beta} in $\epsilon$ gives the familiar relation that a
$\beta$-function is determined solely by the simple UV pole of the
corresponding counterterm.
In the limit  $\epsilon \to 0$, we find
\begin{align}\label{eq:beta-classic}
  \beta_I\Big|_{\begin{smallmatrix}\epsilon\to 0 \\ \text{no eva.}\end{smallmatrix}} = - \rho_I \delta g_I^{(-1)} + \sum_J \rho_J g_J \frac{\partial \delta
  g_I^{(-1)}\!\!\!\!\!\!}{\partial g_J} \,.
\end{align}
Note that $\delta g_I^{(-1)}$ denotes the single-pole counterterms, which
themselves have a loop expansion.

Complications arise when evanescent operators are present.
Although these operators vanish as $\epsilon\to0$, their mixing into physical
operators can survive this limit, as noted by
Bonneau~\cite{Bonneau:1979jx,Bonneau:1980zp}.
For example, an evanescent operator $\mathcal{E}$ inserted into a loop diagram
can mix into a physical operator $\mathcal{P}$.
Since $\mathcal{P} = \mathcal{O}(\epsilon^0)$ whereas $\mathcal{E} =
\mathcal{O}(\epsilon^1)$, the factor of $\epsilon$ in $\mathcal{E}$ can
cancel against a $1/\epsilon$ UV pole of the diagram, leaving a
finite contribution proportional to the physical structure associated with
$\mathcal{P}$.
In what follows, we denote quantities associated with physical and evanescent
structures by an overline and a hat, respectively.

Bondi et al.~\cite{Bondi:1988fp,Bondi:1989gba,Bondi:1989nq} proposed a
formalism to approach the limit $\epsilon \to 0$ and extract RGEs for the
physical couplings $\overline{g}_I \neq 0$.
In this formalism, evanescent couplings are set to zero, $\hat{g}_I = 0$, but
their contributions to the physical $\beta$-functions are retained.
This is dubbed a ``projection'' from the space of all operators to the
submanifold of physical operators.
Counterterms retain their purely singular form,
at the price of supplementing the simple-pole expression~\eq{beta-classic} for
the physical $\beta$-functions with an additional term $C_{IJ} \hat{\beta}_J^\text{Bondi}$,
\begin{align}\label{eq:beta-Bondi}
  \overline{\beta}_I^\text{Bondi} \!\!\!\!= \left(\!\!- \rho_I \delta \overline{g}_I^{(-1)} + \sum_J \rho_J \overline{g}_J
  \frac{\partial \delta \overline{g}_I^{(-1)}\!\!\!\!\!\!}{\partial \overline{g}_J} + \sum_J C_{IJ}
\hat{\beta}_J^\text{Bondi} \!\!\right)\bigg|_{\hat{g},\,\epsilon \to 0} \,.
\end{align}
Here, $C_{IJ} = -\partial \overline{g}_I / \partial \hat{g}_J$, and the evanescent $\beta$-functions read
\begin{equation}
  \hat{\beta}_I^\text{Bondi} = \left(- \rho_I \delta \hat{g}_I^{(-1)} + \sum_J \rho_J \overline{g}_J \frac{\partial \delta
  \hat{g}_I^{(-1)}\!}{\partial \overline{g}_J}\right)\bigg|_{\hat{g},\,\epsilon \to 0}\,.
\end{equation}
Essentially, $C_{IJ}$ plays the role of the finite contribution generated in the prior example.
Note that all higher terms in $\epsilon$ are dropped
in \eq{beta-Bondi} by construction, which already casts doubt on its usefulness for describing the
RG flow of the $(d_0-2\epsilon)$-dimensional theory.

The same finite correction can be implemented directly through a slightly
different renormalisation description.
Instead of simply subtracting the UV poles of amplitudes, one may remove the
actual UV divergences of the underlying momentum integrals, even if they are
obscured by terms $\propto \epsilon$ from evanescent operators.
In the example above, absorbing the $\tfrac1{\epsilon}$ pole masked by the
insertion of a single $\mathcal{E}$ requires a finite counterterm $\propto \mathcal{P}$.
This is also the case once several evanescent operators are inserted, as their contractions
are also $\mathcal{O}(\epsilon)$.
The renormalisation procedure is straightforward, since the subtracted terms are genuine UV
poles and, as such, are local~\cite{Bonneau:1979jx,Bonneau:1980zp}, mass independent,
and computable with infrared-rearrangement techniques (see, e.g.,~\cite{Chetyrkin:1997fm}).
This idea has long been employed for EFTs~\cite{Buras:1989xd}, where it allows anomalous-dimension
matrices to be cast into block-triangular form, separating physical from evanescent
operators~\cite{Dugan:1990df,Herrlich:1994kh}.

Introducing finite counterterms requires a departure from the familiar formula~\eq{beta-classic}
in favour of the more general~\eq{beta}.
In this case, the evanescent counterterms are purely divergent, while the physical counterterms also include finite pieces $\delta\overline{g}_I^{(0)}$.
For now, let us consider the case where evanescent operators are inserted at most once.
Re-expanding~\eq{beta} yields the RGE for the physical sector
\begin{equation}\label{eq:beta-exp}
  \begin{split}
  \overline{\beta}_I = & - \rho_I \delta \overline{g}_I^{(-1)} + \sum_J \rho_J \overline{g}_J
  \frac{\partial \delta \overline{g}_I^{(-1)}\!\!\!\!\!\!}{\partial \overline{g}_J} - \sum_J
  \frac{\partial \delta \overline{g}_I^{(0)}\!\!\!\!\!\!}{\partial \hat{g}_J} \,\hat{\beta}_J \\
  & + \epsilon \mathcal{D}_I \delta \overline{g}_I^{(0)} + \sum_J \left[\rho_J \hat{g}_J \frac{\partial \delta \overline{g}_I^{(-1)}\!\!\!\!\!\!}{\partial \hat{g}_J}
  - \frac{\partial \delta \overline{g}_I^{(-1)}\!\!\!\!\!\!}{\partial \overline{g}_J}\mathcal{D}_J \delta \overline{g}_J^{(0)} \right]\\
  & + \sum_J \frac{\partial \delta \overline{g}_I^{(0)}\!\!\!\!\!\!}{\partial \overline{g}_J} \rho_J \delta \overline{g}_J^{(-1)}
    + \sum_{J,K} \frac{\partial \delta \overline{g}_I^{(0)}\!\!}{\partial \overline{g}_J} \frac{\partial \delta \overline{g}_J^{(0)}\!\!}{\partial \hat{g}_K} \hat{\beta}_K  \\
  & - \sum_{J,K} \frac{\partial \delta \overline{g}_I^{(0)}\!\!}{\partial \overline{g}_J} \frac{\partial \delta \overline{g}_J^{(-1)}\!\!\!\!\!\!}{\partial \overline{g}_K} \left[  \rho_K \overline{g}_K - \mathcal{D}_K \delta \overline{g}^{(0)}_K \right] + \mathcal{O}(\hat{g}^2)
     \,,
  \end{split}
\end{equation}
where we used the shorthand
\begin{equation}
  \mathcal{D}_I X_I = - \rho_I X_I
  + \sum_J \frac{\partial X_I}{\partial \overline{g}_J } \rho_J \overline{g}_J
  + \sum_J \frac{\partial X_I}{\partial \hat{g}_J } \rho_J \hat{g}_J\,.
\end{equation}

For $\hat{g}_I = 0$ and $\epsilon \to 0$, the first line of~\eq{beta-exp}
reproduces the formula~\eq{beta-Bondi} of Bondi et al., where $C_{IJ} = -
\partial\overline{g}_I^{(0)}/\partial\hat{g}_J$.
As such, the correction to the physical couplings in the ``projection'' method
of Bondi~et al.~is recovered here via the finite counterterms.
The crucial difference is that we neither switch off the evanescent couplings nor take the $\epsilon \to 0$ limit.
Thus, starting from the second line of~\eq{beta-exp}, we obtain terms that are absent in
the Bondi et al.~prescription. In fact, the first line also
implicitly contains ${\cal O}(\epsilon)$ terms from the $\hat{\beta}_J$ (see \eq{beta-eva-exp} below),
which are also absent in  \eq{beta-Bondi}.
Hence our $\beta$-function retains the explicit dependence on $\epsilon$ and $\hat{g}$.
It contains all powers of the physical coupling $\overline{g}_I$ and the first contributions
from evanescent operators, i.e., ${\cal O}(\hat{g}_J)$.
The procedure to consistently include ${\cal O}(\hat{g}_J^2)$ terms is analogous.

Crucially, terms $\propto \epsilon$ contribute to the physical $\beta$-function when
dimensional continuation is used to obtain predictions away from $d=d_0$.
Here, evanescent operators do not vanish and cannot be neglected.

The evanescent $\beta$-function reads
\begin{equation}\label{eq:beta-eva-exp}
  \begin{split}
    \hat{\beta}_I = & - \rho_I \delta \hat{g}^{(-1)}_I + \sum_J \rho_J \overline{g}_J \frac{\partial \delta\hat{g}^{(-1)}_I\!\!\!\!\!\!}{ \partial \overline{g}_J}  \\
    & + \sum_J \left[\frac{\partial \delta\hat{g}^{(-1)}_I\!\!\!}{ \partial \hat{g}_J} \rho_J \hat{g}_J  -  \frac{\partial \delta\hat{g}^{(-1)}_I\!\!\!}{ \partial \overline{g}_J} \mathcal{D}_J \delta \overline{g}^{(0)}_J \right]
    + \mathcal{O}(\hat{g}^2).
  \end{split}
  \end{equation}
Due to terms in the first line, setting $\hat{g}_I = 0$
does not automatically lead to $\hat{\beta}_I = 0$, regardless of whether the theory
lives in $d=d_0$ or not.
Hence, simply neglecting the evanescent sector at a fixed point has dire consequences.

This is best illustrated by considering a change of scheme or basis of all couplings,
which corresponds to a transformation $g_I \mapsto g'_I$. Such an operation should leave observables
unaffected. This includes scaling exponents evaluated at the critical point.
They are the eigenvalues of the stability matrix
\begin{align}\label{eq:stab}
  S_{IJ}' &= \frac{\partial \beta'_I}{ \partial g'_J} = \frac{\partial g_K}{\partial g'_J}
  \frac{\partial}{\partial g_K} \left(\frac{\partial g'_I}{ \partial g_L} \beta_L \right)  =
  \frac{\partial g'_I}{\partial g_K} S_{KL} \left(\frac{\partial g'_J}{\partial g_L}\right)^{-1} \,,
\end{align}
where we used $\beta_I = 0$ as the relation is evaluated at a fixed point.
If the map $g_I \mapsto g'_I$ is bijective, the eigenvalues of $S_{IJ}$ do not
change. All transformations between complete bases fulfil this property.
However, if these transformations include projections that remove all
evanescent couplings, it is easy to violate bijectivity.

This has profound
consequences for the scaling dimension of evanescent operators. Although such
operators vanish as $\epsilon \to 0$ and may be regarded as unphysical
for the $d_0$-dimensional theory, their
couplings cannot simply be switched off. Fixed points require zeros in both
physical and evanescent RGEs by tuning both kinds of couplings to specific
values.  Otherwise, scaling exponents are not scheme independent.
This holds for fixed points both in the $\epsilon$-expansion and at fixed dimension.

The validity of this point has been demonstrated explicitly
in~\cite{DiPietro:2017vsp} in the context of four-fermion operators in QED${}_3$~\cite{DiPietro:2015taa,DiPietro:2017kcd}.
Both taking the limit $\epsilon \to 0$ and switching off evanescent operators pose conceptual
problems in Bondi's projection formalism. This projection leads to inconsistent results, e.g., in the critical exponents of the
Gross--Neveu model~\cite{Gracey:2016mio}, which we revisit in this work.\\

\textbf{ Gross--Neveu model.---} We now consider the Gross--Neveu model~\cite{Gross:1974jv}\footnote{
To keep the notation compact, we separate loop factors of $4\pi$ from the couplings.
}
\begin{align}\label{eq:GN}
  \mathcal{L} &= i\overline{\psi}_i \slashed{\partial} \psi_i  + 2\pi g \,
  \underbrace{
    (\overline{\psi}_i \psi_i)
    (\overline{\psi}_j \psi_j)}_
    {=\mathcal{O}_0} +
  \sum_{n=3}^\infty 2\pi g_n  \mathcal{O}_n
\end{align}
featuring Dirac fermions that transform in the fundamental representation of a $\mathrm{U}(N)$ global
symmetry in $(2-2\epsilon)$ dimensions.
The operators $\mathcal{O}_n$ are the four-fermion interactions
\begin{align}\label{eq:evadef}
  \mathcal{O}_n &\equiv \widehat{\mathcal{O}}_n - \sum_{m=1}^\infty a_{n,m} \epsilon^m \mathcal{O}_0
  \quad\text{for}\quad n\geq 3\notag\,,\\
  \mathcal{O}_{1,2} &\equiv \widehat{\mathcal{O}}_{1,2}\,,
\end{align}
with
\begin{align}
  \widehat{\mathcal{O}}_n = \left(\overline{\psi}_i \gamma^{[\mu_1  } \dots \gamma^{\mu_n]}
  \psi_i\right)\left(\overline{\psi}_j \gamma_{[\mu_1  } \dots \gamma_{\mu_n]} \psi_j\right)\,,
\end{align}
where the brackets indicate antisymmetrisation of $\gamma$-matrices~\cite{Dugan:1990df}.

Near two dimensions, the operators $\mathcal{O}_{0,1,2}$ are physical and
$\mathcal{O}_n$ with $n\geq3$ are evanescent.
The physical Gross--Neveu sector
contains only $n=0$. The rightmost terms in~\eq{GN} are all evanescent. The
definition of the evanescent operators is not unique, and we use
the terms $\propto a_{n,m}$ in \eq{evadef} to
parametrise the freedom of choosing the basis, though it is not the most general option.

The bare couplings associated with~\eq{GN} and the bare fermion field are
related to their renormalised counterparts and counterterms via
$g_{n,\text{bare}}=\mu^{2\epsilon}(g_n+\delta g_n)$ and
$\psi_{\text{bare}}=\sqrt{Z_\psi}\,\psi$, respectively.
Following the strategy laid out in the previous section, we
allow for divergent and finite contributions to the counterterm $\delta g$
of the physical coupling, while other counterterms only subtract divergences.
From the counterterms, we can identify a non-trivial fixed point
of the $d=2-2\epsilon$ theory in perturbation theory in $\epsilon$.
Critical exponents are then obtained in the $\epsilon$-expansion, and the
desired power of $\epsilon$ dictates the loop orders required in the
calculation.

In general, the RGEs for physical and evanescent couplings have the expansions
\begin{align}
  \label{eq:betag0}
  \beta_{g}   &\equiv\frac{\mathrm{d}g}{\mathrm{d}\log\mu} = - 2\epsilon g + b\,g^2 + \epsilon  \sum_{m=3}^\infty c_{m} g_m g + \dots \,,\\
  \label{eq:betagn}
  \beta_{g_n} &\equiv\frac{\mathrm{d}g_n}{\mathrm{d}\log\mu}= -2 \epsilon g_n + b^{(n)} \, g^{n+1} + \sum_{m=n-1}^\infty c^{(n)}_{m} \, g_m g + \dots\,,
\end{align}
respectively. At a fixed point, the whole tower of these $\beta$-functions
vanishes. We next establish how to find such a fixed point perturbatively in
$\epsilon$.  We demonstrate this for the leading terms in the $\epsilon$-expansion of the fixed-point
couplings, which we indicate with an asterisk, i.e., $g^*$, $g^*_{n}$.

The fixed-point value of the physical coupling,  $g^*$, starts at ${\cal
O}(\epsilon)$ such that the first two terms in~\eq{betag0} cancel. The only
requirement for this is that the terms proportional to $\epsilon g g_m$ in
\eq{betag0} affect $g^*$ at ${\cal O}(\epsilon^2)$, i.e., that the evanescent
fixed-point couplings $g_n^*$ also start at least at ${\cal O}(\epsilon)$.
Thus, $g^*$ can be extracted to order $\epsilon^\ell$ from its $\ell$-loop
$\beta$-function as long as the required powers of $\epsilon$ in $g_n^*$
have also been obtained from their respective lower-loop $\beta$-functions.

The $b^{(n)} g^{n+1}$ term in \eq{betagn} signals that the physical sector
first mixes into the evanescent couplings $g_n$ at $n$ loops. However, already
at one loop, there is mixing of physical and evanescent operators into evanescent operators,
as seen from the $g_m\,g$ terms in the sum in \eq{betagn}.
This one-loop mixing is also partly hierarchical. The one-loop
insertion of operators $\mathcal{O}_0$ and $\mathcal{O}_m$ cannot generate
Dirac structures higher than those in $\widehat{\mathcal{O}}_{m+1}$.
Thus, the sum in~\eq{betagn} starts with $c^{(n)}_{n-1}$.

As a consequence, the first evanescent coupling is
$g_3^\ast = \mathcal{O}(\epsilon^3)$ at the fixed point.
Note that {\itshape all} the one-loop terms in the sum in \eq{betagn} can
also contribute to this leading $\mathcal{O}(\epsilon^3)$ term of $g_3^\ast$.
The only assumption made is that the leading power of $\epsilon$ in all higher
evanescent fixed-point couplings, $g^*_m$ for $m>3$,
is not smaller than that for $g^*_3$. This shows that the leading
powers of $\epsilon$ do not simply follow from monomials in $g$, but
from mixed monomials, i.e., $g g_m$ at one loop.

This is even more apparent for higher evanescent couplings, for which the
$g^{n+1}$ terms are subleading with respect to the one-loop terms in the sum.
For the next evanescent coupling $g_4$, the classical term cancels against the terms $\propto c^{(4)}_{m}$
with $m\geq 3$. Thus, under the same assumptions as for $g_3^*$, we also find that
$g_4^\ast = \mathcal{O}(\epsilon^3)$.
Analogously, all higher evanescent couplings are expected to be
$g_n^* = \mathcal{O}(\epsilon^3)$. The power counting can change
if $c^{(n)}_{n-1}=0$ for some $\beta_{g_n}$.
The power counting is then no longer obtained from the powers of $g_{n-1}^* g^*$.
Instead, the leading powers of $\epsilon$ would depend on higher evanescent couplings, i.e.,
$g_m$ with $m>n$, or even on higher-loop terms not explicitly
written in \eq{betagn}.
As we shall show below, this is highly relevant for the Gross--Neveu model.

In summary, we have shown that in general all evanescent couplings at the fixed point
are expected to be $g_n^{*}={\mathcal O}(\epsilon^3)$ and are thus all equally
important for determining the physical fixed point from~\eq{betag0}.
The computation of the critical exponents beyond three loops
requires information from the $\beta$-functions of {\itshape the entire tower}
of evanescent operators.

Fortunately, in the Gross--Neveu model the situation is less dire due to the
$\mathcal{C}_\text{half}$~symmetry identified in~\cite{Huang:2025ree},
which acts as
\begin{align}
  \mathcal{C}_\text{half} \mathcal{O}_n = (-1)^{n(n+1)/2} \,\mathcal{O}_n\,.
\end{align}
The physical Gross--Neveu interaction and the evanescent pairs of
operators $\mathcal{O}_{3,4;7,8;\dots}$ are even under this symmetry, while the
physical operators $\mathcal{O}_{1,2}$ and the evanescent pairs
$\mathcal{O}_{5,6;9,10;\dots}$ are odd.  Thus, only
$\mathcal{C}_\text{half}$-even operators are required for renormalisation, while
the others can be switched off~\cite{Huang:2025ree}.

In what follows, we will make use of the $\mathcal{C}_\text{half}$ symmetry
to establish that the evanescent fixed-point couplings are not all $g_n^{*}={\mathcal O}(\epsilon^3)$
but follow the hierarchical power counting
\begin{equation}\label{eq:g*-scaling}
  g^* = \mathcal{O}(\epsilon)\,, \quad
  g_{3+4k}^* = \mathcal{O}(\epsilon^{3+2k}) \,, \quad
  g_{4+4k}^* = \mathcal{O}(\epsilon^{3+2k})
\end{equation}
for non-negative integer $k$, and $g^*_n = 0$ otherwise.
The consequence of the modified power counting in \eq{g*-scaling}
is that for the fixed point of the Gross--Neveu model
only a finite number of evanescent operators must be considered at a given loop
order.\\

\textbf{Proof.---}
To prove~\eq{g*-scaling}, we reiterate that we have established $g^* =
\mathcal{O}(\epsilon)$.
The goal is to identify for every evanescent coupling $g_m$ with $m \geq3$
the smallest power of $\epsilon$, denoted by $w_m$, such that its
fixed-point value $g_m^* = \mathcal{O}(\epsilon^{w_m})$ facilitates
$\beta_{g_{m}^*} = 0$.
As in the previous considerations, we assume that
\begin{equation}\label{eq:almost-hierarchy}
  w_m \geq w_n \quad \text{ for } \quad m > n\,,
\end{equation}
which also accommodates the non-hierarchical scenario in which
all $w_m = w_n$ and the entire tower of evanescent operators is required
to compute critical exponents at finite order.

To find $w_m$, we expand each term in $\beta_{g_m}$ at the fixed point
as a power series in $\epsilon$.
In particular, $\beta_{g_m}$ contains the classical term $(-2\epsilon g_{m})$
as well as the one-loop term $\propto g g_{m}$, both of which scale as
$\mathcal{O}(\epsilon^{1+w_m})$ at the fixed point.
Unless these terms cancel by accident, their contribution to $\beta_{g_m}$ must
be cancelled by other terms, which is only possible if they have the same
$\epsilon$ scaling.
The absence of such accidental cancellations is an underlying assumption
for the proof of the hierarchy in \eq{g*-scaling}. In the results section,
we discuss special cases in which such cancellations occur.
We now proceed to identify the origin of these terms
that control the minimal powers of $\epsilon$.

In general, an $\ell$-loop contribution to the $\beta$-function contains
$(\ell+1)$ insertions of operators $\mathcal{O}_{n_i}$.
These insertions contribute to the $\beta$-function with terms $\propto
\prod_{i=1}^{\ell+1} g^*_{n_{i}} =
\mathcal{O}\left(\epsilon^{\sum_{i=1}^{\ell+1} w_{n_i}}\right)$.
Therefore, the scaling $w_m$ is the minimal power among
all possible insertions, $\{n_i\}$, at any loop order $\ell$,
\begin{equation}\label{eq:condition-wm0}
  w_m = \min_{\ell,\{n_i\}}\,\left[  -1 + \sum_{i=1}^{\ell+1} w_{n_i}\right]\,.
\end{equation}

When $(\ell + 1)$ operators $\mathcal{O}_{n_i}$ are inserted in an $\ell$-loop
diagram, the longest Dirac structure that can be created is that of an operator
$\mathcal{O}_{M(n_1,\dots,\,n_{\ell+1})}$ with
\begin{equation}\label{eq:condition-m0}
  M(n_1,\dots,\,n_{\ell+1}) = - 1 + \sum^{\ell+1}_{i=1} (n_i +1)
  \,.
\end{equation}
All such insertions contribute to $\beta_{g_{M}}$.
We now focus on the case of interest where $M(n_1,\dots,\,n_{\ell+1})$ is $m$.
Apart from the insertions in \eq{condition-m0}, there are further
insertions that contribute to $\beta_{g_{m}}$. However, by construction, they
can also induce longer Dirac structures than $\widehat{O}_m$.
Compared with the $M(n_1,\dots,\,n_{\ell+1}) = m$ insertions, they must
therefore contain more operator insertions, higher evanescent operators or both.
As a consequence of the assumption \eq{almost-hierarchy},
such higher insertions cannot provide lower powers of $\epsilon$ in $\beta_{g_{m}}$
than the $M(n_1,\dots,\,n_{\ell+1}) = m$ ones.
Therefore, the terms controlling the minimal power $\mathcal{O}(\epsilon^{1+w_m})$
in $\beta_{g_m}$ must be among those satisfying \eq{condition-m0}, i.e.,
\begin{equation}\label{eq:condition-m}
  m = M(n_1,\dots,\,n_{\ell+1}) = \ell + \sum^{\ell+1}_{i=1} n_i\,.
\end{equation}
According to~\eq{condition-m}, the minimal scaling $\epsilon^{1+w_m}$ in
$\beta_{g_m}$ is found from an insertion of operators $O_{n_i}$ where all $n_i
< m$.  Thus, we can neglect all terms $\propto g_n$ with $n > m$ and
prove~\eq{g*-scaling} by induction.

Na\"ively, if all evanescent couplings $g_n$ with $n<m$ are included in
$\{n_i\}$, \eq{condition-wm0} suggests that $w_m = w_{m-1}$, because
$\beta_{g_m}$ contains the term $\propto g\,g_{m-1}$.  However, the
$C_\text{half}$-symmetry allows us to set $g_{1+4k} = g_{2+4k} = 0$
consistently at all scales.  Hence the term $\propto g\,g_{2+4k}$ is absent in
$\beta_{g_{3+4k}}$.
This consequence of the $C_\text{half}$-symmetry is the
key to establishing the hierarchy~\eq{g*-scaling}.
To prove the scaling of $g_{3+4k_0}^*$ and $g_{4+4k_0}^*$ by induction,
we assume that the scaling \eq{g*-scaling} holds for
$g_{3+4k}^*$ and $g_{4+4k}^*$ for all $k < k_0$.
We have already established the scaling for the base case $k_0=0$.

Any $\ell$-loop contribution to $\beta_{g_{3+4k_0}}$ can be classified as an
insertion of $x_0$ physical couplings $g$, $x_3$ couplings of type $g_{3+4k_i}$
and $x_4$ insertions of type $g_{4+4k'_j}$ where all $k_{i},\,k'_j < k_0$ and
\begin{equation}\label{eq:insertion-param}
  x_0 + x_3 + x_4 = \ell +1\,.
\end{equation}
As such, an insertion with minimal scaling in $\beta_{g_{3+4k_0}}$
satisfies~\eq{condition-m} in the form
\begin{equation}\label{eq:condition-k0}
  3 + 4k_0 = \ell + 3 x_3 + 4 x_4 +  4 \sum_{i=1}^{x_3} k_i + 4 \sum_{j=1}^{x_4} k'_j\,.
\end{equation}
Combining~\eq{insertion-param} and~\eq{condition-wm0} yields the minimal scaling as
\begin{equation}
  w_{3+4k_0} = \min \Bigg[\ell + 2 x_3 + 2 x_4 + 2 \sum_{i=1}^{x_3} k_i + 2 \sum_{j=1}^{x_4} k'_j \Bigg]\,.
\end{equation}

In conjunction with~\eq{condition-k0}, this yields the lower bound
\begin{equation}\label{eq:naive-bound}
  w_{3+4k_0} = \min_{\ell,\,x_3} \left[2 k_0 + \tfrac32 + \tfrac12 \ell + \tfrac12 x_3 \right] \geq 2 k_0+2\,.
\end{equation}
The lowest value can only be reached at one loop $(\ell = 1)$ and
with no insertion of an $\mathcal{O}_{3+4k}$ operator $(x_3 = 0)$.
Insertions of physical operators are
insufficient as the one-loop term $\propto g^2$ does not contribute to
$\beta_{g_{3+4k_0}}$. More so, the term $\propto g\,g_{2+4k_0}$
vanishes since $g_{2+4k_0}$ is $C_\text{half}$-odd.
Thus, the only possibility to realise the
lowest value of~\eq{naive-bound} is via a one-loop insertion
$\propto g_{4+4k_1} g_{4+4k_2}$.
However, this contradicts \eq{condition-k0}, which implies
\begin{equation}
  k_0 = \tfrac32 + k_1 + k_2
\end{equation}
and can never be fulfilled for any integer values of $k_{0,1,2}$.
As no actual case for the lower bound~\eq{naive-bound} exists, it can be sharpened to
\begin{equation}
  w_{3+4k_0} \ge 2k_0+3\,,
\end{equation}
such that $g_{3+4k_0}^* = \mathcal{O}(\epsilon^{3+2k_0})$.
As $\beta_{4+4k_0}$ does contain the term $\propto g\,g_{3+4k_0}$, it follows that,
barring accidental cancellations,
both couplings must scale like $\mathcal{O}(\epsilon^{3+2k_0})$ as proposed
in~\eq{g*-scaling}. This concludes the induction proof of \eq{g*-scaling}.\\

\textbf{Results.---}
We now proceed to recompute critical exponents up to four loops using our computational
setup~\texttt{MaRTIn}~\cite{Brod:2024zaz,Nogueira:1991ex,Davies:2026cci}, leveraging the
\texttt{FMFT}~\cite{Pikelner:2017tgv} package to reduce all scalar integrals to the finite set of
masters given in~\cite{Gracey:2016mio}.
Using~\eq{beta}, we obtain the $\beta$-functions
\begin{align*}
  \beta_{{g}} &= - 2 \epsilon {g} -4 (N-1) {g}^2 + 4\epsilon [4 + 2 N a_{3,1} - a_{4,1}
  ] {g}_3 {g} \\
  &\phantom{=\ } + 4 \epsilon [ 4+ 4 a_{3,1} + (2N-5) a_{4,1}] {g}_4 {g} + 8 (N-1) {g}^3
  \\
  &\phantom{=\ } + 4 (N-1)(2N-7) {g}^4  - \tfrac43 (N-1) [8N^2 + 76 N \\
  &\phantom{= [\ }- 96 + 24 (11N-17) \zeta_3+ (3\zeta_3 - 4)a_{3,1}]{g}^5\,,
  \refstepcounter{equation}\tag{\theequation}\label{eq:beta-g}  \\[1em]
  \beta_{{g}_3} &= - 2 \epsilon {g}_3 +  8 [{g}_3 + 2\,{g}_4 ] {g} \\
  &\phantom{=\ } - 16 [(N+4){g}_3 + 6 (N+2){g}_4 ]{g}^2  + [3\zeta_3 - 4] {g}^4 \\
  &\phantom{=\ } + \tfrac43 [1 + 28N - 12 \zeta_3 (N+1) - \tfrac92\zeta_4(2N-1)]{g}^5 ,
  \refstepcounter{equation}\tag{\theequation}\label{eq:beta-g3}\\
  \beta_{{g}_4} &= - 2 \epsilon {g}_4  - 4 [{g}_3 + 3\,{g}_4] {g} \\
  &\phantom{=\ } + 8 [(N+2){g}_3 + (5N+6){g}_4 ] {g}^2 \\
  &\phantom{=\ } + [ - \tfrac{107}6 + 18 \zeta_3 + 3\zeta_4 - 5 \zeta_5] {g}^5
  \,,\refstepcounter{equation}\tag{\theequation}\label{eq:beta-g4}
\end{align*}
where we do not include terms that would contribute to the
$\mathcal{O}(\epsilon^5)$ term in $g^*$.

With these RGEs at hand, we compute the fixed points in $(2-2\epsilon)$ dimensions via
$\beta_{{g}_n} = 0$. This yields
\begin{align*}
  {g}^* &= -\tfrac{1 }{2(N-1)}\epsilon + \tfrac{1}{2(N-1)^2}\epsilon^2  - \tfrac{(2N+1)
  }{8(N-1)^3} \epsilon^3 - \tfrac{1}{24 N (N-1)^4} \epsilon^4 \big[ \\
  &\phantom{=\ } 4N^3 + 4 N^2 (2+33\zeta_3) - 3 N (1+ 68\zeta_3) + 12 - 9 \zeta_3 \\
  &\phantom{=\ } - \tfrac{3\zeta_3-4}{N-3} \big(\tfrac12 (2N^2 - 9 N + 6) a_{3,1} + \tfrac34 (N-1)
  a_{4,1}\big)
  \big]\,, \tag{\stepcounter{equation}\theequation} \\[1em]
  {g}_3^* &= \tfrac{(3\zeta_3 -4)(N-4) }{32 N (N-1)^3 (N-3)} \epsilon^3 \,,\qquad
  {g}_4^* =\tfrac{(3\zeta_3 -4)}{32 N (N-1)^3 (N-3)}\epsilon^3\,,
  \tag{\stepcounter{equation}\theequation}
\end{align*}
where we retain only powers of $\epsilon$ fixed at four loops.
We discuss the complications arising when $N=1/2$, $N=1$ and $N=3$ further below.

Diagonalising the stability matrix~\eq{stab} at this fixed point gives the eigenvalue
associated with the Gross--Neveu coupling direction,
\begin{align}
  \vartheta_{g} &=  2 \epsilon + \tfrac{2\epsilon^2}{(N-1)} - \tfrac{(2N-3) \epsilon^3}{(N-1)^2}
  - \tfrac{2\epsilon^4}{(N-1)^3(2N-1)}\big[5 + \tfrac{99}2\zeta_3
 \refstepcounter{equation}\tag{\theequation}\label{eq:theta-g} \\
 &  - (\tfrac{23}2 + 135\zeta_3)N + (10 + 66\zeta_3)N^2  + 2N^3  \big]
 + {\cal O}(\epsilon^5)\,. \notag
\end{align}
Crucially, all scheme-dependent coefficients $a_{n,m}$ explicitly cancel.
The leading evanescent eigenvalues are likewise independent of $a_{n,m}$ and read
\begin{align}\label{eq:eva-crit}
  \vartheta' = - \tfrac{2N}{(N-1)} \epsilon + \mathcal{O}(\epsilon^2)\,,\quad
  \vartheta'' = - \tfrac{2(N-3)}{(N-1)} \epsilon + \mathcal{O}(\epsilon^2)\,.
\end{align}

Similarly, we compute the anomalous dimension of the mass operator $\overline{\psi}_i \psi_i$.
Up to four loops, it reads
\begin{align*}
  \gamma_M &= -2(2N-1) {g} + 2\epsilon [ 4 + (2N-1)a_{3,1}] {g}_3 \\
  &\phantom{=\ } + 2\epsilon [ 4 + (2N-1)a_{4,1}] {g}_4 + 2(2N-1) {g}^2 \\
  &\phantom{=\ } + [6 - 20 N + 16 N^2] {g}^3  \\
  &\phantom{=\ }+ [\tfrac23 (2N-1)(57-46N-20N^2  ) \\
   &\phantom{= + [\ } + 8 \zeta_3 (N-1)(2N-1)(2N-13) \\
   &\phantom{= + [\ } + (\zeta_3 - \tfrac43) (2N - 1 ) a_{3,1}  ] {g}^4
   \,.\refstepcounter{equation}\tag{\theequation}\label{eq:AD-M}
\end{align*}
At the fixed point, the mass anomalous dimension expanded in $\epsilon$ reads
\begin{align*}
  \gamma_M^* &= \frac{2N-1}{N-1}\epsilon - \tfrac{(2N - 1)}{2(N-1)^2} \epsilon^2 -
  \tfrac{(2N-1)N}{2(N-1)^3} \epsilon^3  \\
  &\phantom{=\ } + \tfrac{1}{(N-1)^4} \big[ (2\zeta_3 - 1) N^3 + (5+6\zeta_3) N^2 \\
  &\phantom{=\ } - (1 + \tfrac{49}2 \zeta_3) N + \tfrac38 (1+26 \zeta_3 )
  \big]\epsilon^4 + \mathcal{O}(\epsilon^5)
  \refstepcounter{equation}\tag{\theequation}\label{eq:theta-M}\,,
\end{align*}
for which again all $a_{n,m}$ drop out as required by scheme independence.

Finally, we obtain the field anomalous dimension of the $\overline{\psi}_i i \slashed{\partial}
\psi_i$ operator up to four loops as
\begin{align*}
  \gamma_{\psi} &= \frac{\mathrm{d} \log Z_\psi}{\mathrm{d} \log \mu} = 2(2N-1) {g}^2 - 4
  \epsilon [ 4 + (2N-1) a_{3,1}]{g}_3 {g} \\
  &\phantom{=\ } - 4 \epsilon [ 4 + (2N-1) a_{4,1}]{g}_4 {g} - 4 (N-1)(2N-1){g}^3 \\
  &\phantom{=\ } - 8[ -2 N^3 + 8 N^2 - 7N + \tfrac74]
  {g}^4\,.\refstepcounter{equation}\tag{\theequation}\label{eq:AD-field}
\end{align*}
Applying the $\epsilon$-expansion of the fixed points, we find
\begin{align*}
  \gamma_{\psi}^*
  &= \frac{2N-1}{2(N-1)^2}\epsilon^2
   + \frac{(2N-1)(N-3)}{2(N-1)^3}\epsilon^3 \\
  &\phantom{=\ }+ \frac{(2N-1)(4N^2-22N+25)}{8(N-1)^4}\epsilon^4
   + \mathcal{O}(\epsilon^5)\,.
  \refstepcounter{equation}\tag{\theequation}\label{eq:theta-psi}
\end{align*}

We now compare our results to those of~\cite{Gracey:2016mio}, which have been
obtained via the ``projection'' method of Bondi et al.~\cite{Bondi:1988fp,Bondi:1989gba,Bondi:1989nq}.
Note that in~\cite{Gracey:2016mio}, the basis of
evanescent operators is fixed to $a_{n,m} = 0$. However, we will retain these coefficients as a
check of scheme independence. Bondi's procedure
includes a ``projection'' to obtain physical RGEs, after which the evanescent operators are simply
ignored.
We have fully reproduced the very same ``projected'' RGEs
$\beta_{{g}}$~\eq{beta-g}, $\gamma_M$~\eq{AD-M} and $\gamma_{\psi}$~\eq{AD-field} as
in~\cite{Gracey:2016mio} by setting $a_{n,m} = 0$ and ${g}_{3,4} = 0$.
Note, however, that we also find $\beta_{{g}_{3,4}} \neq 0$ in this limit.

Recomputing the scaling dimensions for the physical coupling and mass parameter
with this approach, we find differences from our results~\eq{theta-g}
and~\eq{theta-M} in the ${\cal O}(\epsilon^4)$ terms
\begin{align}
  (\vartheta_g)_\text{Bondi} &= \dots + \tfrac{1}{(N-1)^3} \big[6 + 102\zeta_3 - 11
  (1+6\zeta_3) N  \notag \\
  &\phantom{= \dots + \tfrac{\epsilon^4}{(N-1)^3} \big[}- 2 N^2 + (1 - \tfrac34 \zeta_3)
  a_{3,1}\big]\epsilon^4\,, \\
    (\gamma^*_M)_\text{Bondi} &= \dots + \tfrac{(2N-1)}{24(N-1)^4} \big[ 15 - 252 \zeta_3   +  6 (9
    + 14 \zeta_3) N  \notag \\
  &\phantom{= \ }+ 12 (2\zeta_3 - 1) N^2 + (\tfrac92\zeta_3 - 6) a_{3,1}\big] \epsilon^4\,.
\end{align}
Unlike in~\eq{theta-g} and~\eq{theta-M}, the arbitrary parameter $a_{3,1}$ for
the choice of the evanescent basis does not drop out. Thus, the results
of~\cite{Gracey:2016mio} contain spurious scheme dependence. Furthermore,
even with the choice $a_{3,1} = 0$, the scheme-independent results in
\eq{theta-g} and~\eq{theta-M} are not reproduced. For the field anomalous
dimension $\gamma_{\psi}^*$~\eq{theta-psi}, our calculation agrees
with~\cite{Gracey:2016mio}.  However, this is likely accidental as the quantity
receives its first corrections only at two loops, and the corresponding scheme
issues will manifest starting at five loops.

We now study the impact of this correction in $d=2+\varepsilon$ dimensions
for $N=4$, which in $d=3$ describes the critical quantum anomalous Hall transition
in graphene~\cite{Zerf:2017zqi,Han:2024ird,Rein:2025cje}.\footnote{
This transition belongs to the $\mathrm{O}(8)$-symmetric Gross--Neveu--Yukawa
and not the chiral Ising universality class.
These two universality classes are often conflated in the literature,
as discussed in~\cite{Erramilli:2022kgp}.}
To adhere to the commonly used convention, we set
  \begin{equation*}
    \epsilon = -\varepsilon/2\,.
  \end{equation*}
From~\eq{theta-g}, \eq{theta-M} and~\eq{theta-psi}, we determine the critical
exponents $\nu^{-1}=-\vartheta_g$, $\eta_\psi=\gamma_\psi^*$ and
$\eta_\phi=d+2\gamma_M^*$ as
\begin{align*}
  \eta_\psi &= \tfrac7{72} \varepsilon^2 - \tfrac7{432} \varepsilon^3  + \tfrac7{10368}
  \varepsilon^4 + \mathcal{O}(\varepsilon^5)\,, \\
  \eta_\phi &= 2 - \tfrac43\varepsilon - \tfrac7{36}\varepsilon^2  + \tfrac7{54}\varepsilon^3   +
  \left(\tfrac{11}{576} + \tfrac{181}{864} \zeta_3\right)\varepsilon^4 +
  \mathcal{O}(\varepsilon^5)\,,\\
  \nu^{-1} &= \varepsilon - \tfrac16 \varepsilon^2 - \tfrac5{72} \varepsilon^3 +
  \left(\tfrac{247}{1512} + \tfrac{377}{1008} \zeta_3\right)\varepsilon^4 +
  \mathcal{O}(\varepsilon^5)\,.  \tag{\stepcounter{equation}\theequation}
\end{align*}
The differences from the results of~\cite{Gracey:2016mio} lie in the terms $\propto \varepsilon^4$ in $\nu^{-1}$ and
$\eta_{\phi}$. For the former, the coefficient $0.61281$ is corrected to $0.61294$. In
$\eta_{\phi}$, the correction changes $0.27077$ to $0.27092$. Thus, even at $\varepsilon = 1$,
the numerical impact is negligible compared to other uncertainties.
We also note that our four-loop corrections leave the leading and
next-to-leading orders of the large-$N$ expansion unaffected.

We briefly comment on other values of $N$.
The choice $N = 1$ corresponds to the Abelian Thirring model,
where $\beta_{{g}}$ vanishes in strictly two dimensions~\cite{Bondi:1988fp,Bondi:1989nq}.
This is indeed the case in~\eq{beta-g} when $\epsilon = 0$ and ${g}_{3,4} = 0$.
As such, $\epsilon \neq 0$ only yields the trivial Gaussian fixed point.
For $N=\tfrac12$, the theory corresponds to the $\mathrm{O}(1)$ Gross--Neveu model
with a single Majorana fermion, whose interaction $\mathcal{O}_0$ vanishes.
Thus, the fixed point ${g}^*$ does not exist, and again the expansion
in~\eq{theta-g} does not apply.
The value $N=3$ is an exceptional case in which the usual hierarchy for the
tower~\eq{g*-scaling} breaks down due to an accidental cancellation,
which modifies the leading $\epsilon$ scaling of $g_3^*$ and $g_4^*$.
To see this, we insert $g^*=-\epsilon/4+\dots$ and the assummed scaling
$g_i^*=u_i\epsilon^3+\dots$ for $i=3,4$ into~\eq{beta-g3}
and~\eq{beta-g4}. At order $\epsilon^4$, the fixed-point
conditions read
\begin{equation}
  \label{eq:Gi}
  0=-4(u_3+u_4)+\frac{3\zeta_3-4}{256}\,,\qquad
      0=u_3+u_4\,.
\end{equation}
The solution $u_3 = -u_4$ of the second equation leaves the three-loop
contribution $\propto (3\zeta_3-4)$ in the first uncancelled.
The cancellation is thus only possible if $g_{3,4}^* = \mathcal{O}(\epsilon^2)$
instead of $g_{3,4}^* = \mathcal{O}(\epsilon^3)$.
In consequence, the tower of evanescent operators does not
follow the decoupling pattern discussed
here. In particular, this already affects the $\mathcal{O}(\epsilon^3)$ terms in
$\eta_\phi$ and $\nu^{-1}$.
Whether the $N=3$ fixed point can be
determined with a finite number of evanescent operators at fixed order is left
for future work.\\

\textbf{ Conclusion.---}
In this work, we have revisited the treatment and effect of marginal evanescent
interactions around fixed points of the RG flow.
Since evanescent operators by definition do not vanish in non-integer dimensions,
both physical and evanescent couplings must admit a fixed point.
The critical exponents should thus be extracted from the full stability matrix,
which ensures their scheme independence.
We have proposed a practical renormalisation prescription correcting the formalism of
Bondi~\cite{Bondi:1988fp,Bondi:1989gba,Bondi:1989nq}.
It entails introducing non-divergent counterterms to subtract UV poles
of the underlying loop integrals even when they are masked by evanescent
factors. In this sense, it is still the mass-independent $\overline{\textrm{MS}}$ scheme.
This generalises the scheme frequently encountered in the context of
EFTs~\cite{Buras:1989xd,Dugan:1990df,Herrlich:1994kh}, which, however, aims
at obtaining predictions in integer dimensions, i.e., $d=4$, and not
fixed points across dimensions.

Unfortunately, the conclusion that evanescent operators contribute to the
fixed point can have dire consequences.
Similarly to the findings of~\cite{DiPietro:2017vsp}
for irrelevant interactions in QED$_3$, we also find here for marginal interactions
that the infinite tower of evanescent operators
in general affects the fixed point even at fixed order in perturbation theory.
In this work, we demonstrated how to identify such cases and consistently treat the evanescent tower.

There is also a connection to the Breitenlohner--Maison--'t Hooft--Veltman
(BMHV) scheme~\cite{tHooft:1972tcz,Breitenlohner:1977hr}, which is the only
known consistent treatment of $\gamma_5$ in dimensional regularisation.
The scheme violates chiral symmetries, and non-symmetric, finite counterterms
are required to restore them. Recently, an
algorithm~\cite{Belusca-Maito:2020ala,Belusca-Maito:2022wem,Belusca-Maito:2023wah}
to compute such counterterms has been developed.
There, symmetry-restoring counterterms must cancel UV poles
masked by certain evancescent structures, similar to the finite counterterms in this work.
Furthermore, the BMHV scheme also requires evanescent counterterms,
and their impact on the RG flow cannot be neglected~\cite{Schubert:1988ke}.
We propose to retain these operators and treat them with the
description defined here.
The RGEs can then be computed via~\eq{beta},
which is simpler than using the prescription
in~\cite{Belusca-Maito:2022wem}.

As a direct application of this work, we correct the four-loop literature
results for the Gross--Neveu theory~\cite{Gracey:2008mf,Gracey:2016mio}.
Our work lays the conceptual groundwork for higher-order computations
and warrants careful investigations of studies such
as~\cite{Bennett:1999he,Ali:2001he,Gracey:2012gx,Gracey:2025jnh} that rely on
Bondi's algorithm without entering into the details of the evanescent tower.

Fortunately, the evanescent tower decouples in the Gross--Neveu model due
to the $\mathcal{C}_\text{half}$ symmetry~\cite{Huang:2025ree}. We have used this to prove
that this decoupling holds at all loop orders.
Other theories require the inclusion of an
infinite tower of evanescent operators, even at finite order in the
$\epsilon$-expansion.
This is the case when QED${}_3$ is approached from
$d=4-\epsilon$~\cite{DiPietro:2015taa,DiPietro:2017kcd,DiPietro:2017vsp}, which
could only be overcome by summing over all evanescent operators---a procedure
that is in general impractical.
Another case in the present context is the non-Abelian Thirring model~\cite{Bennett:1999he}.
Here, the physical operator is $\mathcal{C}_\text{half}$-odd.
As a consequence, our proof for the decoupling of the evanescent tower does not apply.
We find by direct computation
that the entire tower contributes to
the fixed point already at $\mathcal{O}(\epsilon)$.
Hence, the scheme-independent prediction of critical exponents at two-loop order
would have to include the resummation of all evanescent contributions.

Our findings are also relevant for the Gross--Neveu--Heisenberg model,
which describes the critical transition between a Dirac semimetal and an
antiferromagnetic insulator. Recent quantum Monte-Carlo studies~\cite{Lang:2025cwl,
wang2026resolvingQCHoneycomb} and a proposed realisation in twisted
WSe$_2$~\cite{Ma:2025Mott,Biedermann:2025dma} motivate pursuing
higher-order predictions for its critical exponents.
The corresponding Fierz-complete description in $d=2+\varepsilon$
contains vector and pseudoscalar interactions~\cite{Ladovrechis:2022aof},
generating additional $\mathcal{C}_\text{half}$-odd evanescent operators.
While the current one-loop literature results are unaffected by our findings,
higher-loop extensions will face an infinite tower of evanescent operators.\\

\textbf{ Acknowledgments.---}
We thank Lorenzo Di Pietro, John Gracey, Igor Herbut, and Michael Scherer
for discussions.
Y.S.~acknowledges support from ANID under FONDECYT project No.~1231056
and Exploraci\'on Project No.~13250014. E.S.~and T.S.~are supported by the Deutsche
Forschungsgemeinschaft (DFG, German Research Foundation) under Germany’s
Excellence Strategy – Cluster of Excellence ``Color meets Flavor'', EXC 3107 – Project-ID
533766364.
E.S.~and M.U. are
supported by the Mercator Research Center Ruhr under Project 
No.~Ko-2022-0012.
M.U.~is supported by the doctoral scholarship programme
of the \textit{Studienstiftung des deutschen Volkes} and thanks the
Simon Fraser University and Igor Herbut for their kind hospitality during
the final stages of this work.

\vspace*{0.5em}
\FloatBarrier
\vspace*{-3em}
\bibliographystyle{JHEP}
\bibliography{references}

\end{document}